\documentclass[letterpaper,11pt]{article}

\usepackage[english]{babel}

\usepackage[margin=1in]{geometry}

\usepackage{ragged2e}
\usepackage{tabularx}
\usepackage{booktabs}
\usepackage{array}
\usepackage{enumitem}
\usepackage{todonotes}

\usepackage{graphicx}
\usepackage{amsfonts,amsmath,amssymb,amsthm}
\usepackage{mathtools}
\IfFileExists{comment.sty}{\usepackage{comment}}{}
\usepackage{xcolor}
\usepackage{tikz}
\definecolor{ForestGreen}{rgb}{0.1333,0.5451,0.1333}
\definecolor{DarkRed}{rgb}{0.80,0,0}
\definecolor{Red}{rgb}{1,0,0}
\usepackage[bookmarks,plainpages=false,colorlinks=true,citecolor=red,linkcolor=blue,anchorcolor=red,urlcolor=blue,linktoc=all]{hyperref}
\usepackage{cleveref}
\usepackage{algorithm}
\usepackage[noend]{algpseudocode}
\usepackage{booktabs}
\usepackage{multirow}
\IfFileExists{color-edits.sty}{%
  \usepackage{color-edits}
  \addauthor[Yingxi]{yl}{blue}
  \addauthor[Mingwei]{mw}{red}
  \addauthor[Ellen]{ev}{purple}
}{}

\theoremstyle{plain}
\newtheorem{theorem}{Theorem}
\newtheorem{lemma}{Lemma}

\newtheorem{corollary}{Corollary}
\newtheorem{claim}{Claim}

\theoremstyle{definition}

\newtheorem{remark}{Remark}

\crefname{fact}{fact}{facts}
\Crefname{fact}{Fact}{Facts}
\crefname{claim}{claim}{claims}
\Crefname{claim}{Claim}{Claims}

\newcommand{\R}{\mathbb R}
\newcommand{\Z}{\mathbb{Z}}
\newcommand{\E}{\mathbb E}
\newcommand{\D}{\mathbb{D}}

\newcommand{\calM}{\mathcal{M}}

\newcommand{\calS}{\mathcal{S}}
\newcommand{\calR}{\mathcal{R}}

\newcommand{\calX}{\mathcal{X}}

\newcommand{\calA}{\mathcal{A}}

\newcommand{\bfm}{\mathbf{m}}

\newcommand{\bfy}{\mathbf{y}}

\newcommand{\bfx}{\mathbf{x}}

\newcommand{\norm}[1]{\lVert #1\rVert}

\usepackage{color}

\newcommand{\bfM}{\mathbf{M}}
\newcommand{\Dup}{\operatorname{Dup}}
\newcommand{\Abs}{\operatorname{Abs}}

\newcommand{\ceil}[1]{\left \lceil #1 \right \rceil}

\DeclareMathOperator{\OPT}{OPT}

\newcommand{\X}{\mathcal X}

\newif\ifshowchanges
\showchangesfalse
\newcommand{\revisioncolor}{\ifshowchanges\color{blue}\hypersetup{linkcolor=blue,citecolor=blue,urlcolor=blue}\fi}
\DeclareRobustCommand{\changed}[1]{{\revisioncolor #1}}

\newcommand{\sourceref}[2]{\hyperlink{cite.#1}{#2}}
\newcommand{\proofheading}[3]{%
  #1[\texorpdfstring{Proof of #2~\ref*{#3}}{Proof of #2 \getrefnumber{#3}}]%
    {\changed{Proof of #2~\ref{#3}}}%
}

\newcommand{\Prob}{\mathbb P}
\allowdisplaybreaks[1]

\title{A Sharp Finite-Sample Matching Inequality\\
with Applications to Stochastic Online Metric Matching}
\author{Mingwei Yang and Sophie H.\ Yu\thanks{M. Yang is with the Department of Management Science and Engineering, Stanford University, Stanford CA, USA,
\texttt{mwyang@stanford.edu}.
S.\ H.\ Yu is with The Wharton School of Business, University of Pennsylvania, Philadelphia PA, USA,  \texttt{hysophie@wharton.upenn.edu}.
}}
\date{\today}

\begin{document}
\maketitle
\hypersetup{hypertexnames=false}

\begin{abstract}
Let $\OPT(n)$ denote the expected minimum matching cost between two independent samples of $n$ i.i.d.\ points from a common distribution on a metric space.
For every $n\ge1$, we prove the finite-sample matching inequality
\[
 \sum_{i=1}^n\frac{\OPT(i)}{i}
 \le\left(2-\frac1{\sqrt n}\right)\OPT(n),
\]
improving upon the bound of $5\OPT(n)$ established by \cite{BansalEtAl26}.
Both the leading constant $2$ and the order $n^{-1/2}$ of the correction are sharp.

We apply this inequality to stochastic online metric matching, where $n$ servers are fixed in advance and $n$ i.i.d.\ requests arrive sequentially and must each be matched immediately and irrevocably to an unused server, with the goal of minimizing the total matching distance.
In particular, we obtain a $5$-competitive algorithm when the request distribution is known and a $9$-competitive algorithm when it is unknown.
These results improve upon the respective competitive ratios of $11$ and $45$ established by \cite{BansalEtAl26}.
\end{abstract}

{\small\tableofcontents}
\clearpage

\section{Introduction}

In the \emph{online metric matching} problem, $n$ servers are given in a
metric space $(\X,d)$, and $n$ requests arrive sequentially.
Each request must immediately and irrevocably be matched to an unused
server, incurring a cost measured by their distance.
The objective is to minimize the total matching cost.
This problem provides a basic model for allocating spatially
distributed resources to arriving requests and has attracted attention in theoretical computer
science and operations research~\cite{BBGN14,DBLP:conf/sigecom/AkbarpourALS22,BFP23,CKKZ,YY}.

In the adversarial model where the request sequence can be arbitrary, the optimal competitive ratio achievable by deterministic algorithms is $2n-1$~\cite{KP93,KMV94,Raghvendra16}, while randomized algorithms can achieve an
$O(\log^2 n)$ competitive ratio~\cite{BBGN14} and face an $\Omega(\log n)$ lower
bound~\cite{MNP06}.

The pessimistic nature of the adversarial model motivates the investigation of the stochastic model, where requests are independently drawn from a common distribution $\D$.\footnote{Throughout,
we assume that $\D$ has finite first moment.}
When $\D$ is known to the algorithm, \cite{GGPW19} propose the \emph{Fair-Bias} algorithm that is $O((\log\log\log n)^2)$-competitive on general metrics and $9$-competitive on tree metrics, and \cite{YY} further apply the \emph{Simulate--Optimize--Assign--Repeat (SOAR)} algorithm of \cite{CKKZ} to achieve a constant competitive ratio for $[0, 1]^d$ with $d \geq 3$ when the density of $\D$ is upper bounded by a constant.

More recently, \cite{FMV26,FanKang26} establish constant competitive ratios even when $\D$ is unknown to the algorithm via variants of Fair-Bias, and the constant is subsequently improved by \cite{BansalEtAl26} via analyzing SOAR.
Notably, analyzing the competitive ratio of SOAR reduces to proving a specific finite-sample matching inequality that may be of independent interest.
In this paper, we establish the sharp bound for this finite-sample matching inequality.
As consequences, we obtain an asymptotically tight competitive ratio for SOAR when servers and requests are i.i.d., and improve the competitive ratios for stochastic online metric matching with fixed servers.

\subsection{Main results}

It is known that, when all servers and requests are independently drawn from $\D$, showing $\alpha$-competitiveness of SOAR reduces to proving the following finite-sample matching inequality:
\begin{align}\label{eqn:fin-sam-mat-ineqn}
    S(n) := \sum_{i=1}^n \frac{\OPT(i)}{i}
    \leq \alpha \cdot \OPT(n),
\end{align}
where $\OPT(i)$ denotes the expected minimum matching cost between two sets of $i$ points, all independently drawn from $\D$, with $\OPT(0):=0$.
In particular, $S(n)$ is precisely the expected cost incurred by SOAR (see \cite[Theorem~1]{CKKZ} and \cite[Lemma 4]{YY}), while $\OPT(n)$ is the offline benchmark.
\cite{BansalEtAl26} show that \eqref{eqn:fin-sam-mat-ineqn} holds with $\alpha = 5$.
As our main result, we show that \eqref{eqn:fin-sam-mat-ineqn} holds with $\alpha = 2 - 1/\sqrt{n}$.

\begin{theorem}\label{thm:finite-sample-match-ineqn}
For every distribution $\D$ on a metric space and every $n\ge1$,
\begin{equation}\label{eq:pool-growth}
 \frac{\OPT(n)}n\le 2\bigl(\OPT(n)-\OPT(n-1)\bigr).
\end{equation}
Consequently,
\begin{equation}\label{eq:target}
 S(n)
 \le\left(2-\frac1{\sqrt n}\right)\OPT(n).
\end{equation}
\end{theorem}

\begin{remark}
We remark that the inequalities in \Cref{thm:finite-sample-match-ineqn} hold even when $\D$ can depend on $n$.
Moreover, both the constant $2$ and the order $n^{-1/2}$ of the correction in \Cref{thm:finite-sample-match-ineqn} are sharp, even when $\D$ is distributed uniformly over two locations with distance one.
Indeed, in this case, we show in Appendix~\ref{app:sharpness} that
\[
 \frac{S(n)}{\OPT(n)}=2-\sqrt{\frac{\pi}{n}}+o(n^{-1/2}).
\]
Consequently, when servers and requests are independently drawn from the same distribution, the worst-case competitive ratio of SOAR converges to $2$.
\end{remark}

Euclidean matching has received considerable attention in the literature~\cite{DBLP:conf/icalp/GuptaL12,Rag18,BFP23,Kanoria25,CKKZ,YY,LVY26,YYGreedy26}.
For the uniform distribution on the Euclidean unit cube, we further determine the exact asymptotic ratio between $S(n)$ and $\OPT(n)$.

\begin{corollary}\label{cor:euclidean}
For the uniform distribution on $[0,1]^d$ with Euclidean distance,
\[
 \lim_{n\to\infty}\frac{S(n)}{\OPT(n)}
 =\begin{cases}
  2 & d=1,\\
  \dfrac{d}{d-1} & d\ge2.
 \end{cases}
\]
\end{corollary}

Next, we apply \Cref{thm:finite-sample-match-ineqn} to derive algorithms when servers are fixed and requests are independently drawn from $\D$.
When $\D$ is known to the algorithm, our algorithm has a competitive ratio of $5$, improving upon the competitive ratio of $11$ by \cite{BansalEtAl26}.
Moreover, the resulting algorithm admits a uniform-deletion property that will be useful when proving \Cref{cor:unknown-iid}.

\begin{theorem}\label{thm:known-iid}
For any $n$ fixed servers and $n$ i.i.d.\ requests with known distribution $\D$, there exists a $5$-competitive algorithm.
Moreover, conditional on the history before each arrival, the algorithm matches the arriving request to each of the $k$ remaining servers with probability $\frac{1}{k}$.
\end{theorem}

Using Theorems~\ref{thm:finite-sample-match-ineqn} and~\ref{thm:known-iid}, we show that the Empirical-Fair-Bias algorithm of \cite{FMV26}, which does not need to know $\D$, is $9$-competitive.
This improves upon the competitive ratio of $45$ shown by \cite{BansalEtAl26}.

\begin{theorem}\label{cor:unknown-iid}
For any $n$ fixed servers and $n$ i.i.d.\ requests with unknown distribution $\D$, there exists a $9$-competitive algorithm.
\end{theorem}

\subsection{Related work}

\paragraph{Adversarial online metric matching.}
When all inputs are adversarial, \cite{KP93,KMV94} establish the optimal competitive ratio $2n-1$ for deterministic algorithms.
For randomized algorithms, \cite{MNP06} achieve an $O(\log^3 n)$ competitive ratio and give an $\Omega(\log n)$ lower bound.
\cite{BBGN14} later improve the upper bound for randomized algorithms to $O(\log^2 n)$.
On the line, \cite{Rag18} gives a deterministic $O(\log n)$-competitive
algorithm, while \cite{PS23} prove an
$\Omega(\sqrt{\log n})$ lower bound even for randomized algorithms.
When the arrival order is randomly permuted, \cite{Raghvendra16} achieves the optimal competitive ratio $\Theta(\log n)$.

\paragraph{Stochastic online metric matching.}
For known distributions, \cite{GGPW19} introduce Fair-Bias and obtain constant
competitiveness on trees and an $O((\log\log\log n)^2)$ competitive ratio on general
metrics. \cite{Kanoria25} gives
constant-competitive algorithms when servers and requests are i.i.d. uniform
on $[0,1]^d$ for every fixed dimension. \cite{YY} achieve
constant competitiveness for adversarial servers and smooth request distributions on $[0,1]^d$ with $d\ge3$.
\cite{LVY26} allows independent requests from
potentially different smooth distributions, achieving constant
competitiveness for fixed $d\ne2$ given one sample from each
distribution.
\cite{CKKZ,Kumar26} consider more general cost functions and focus on regret guarantees.
Another line of work \cite{DBLP:conf/sigecom/AkbarpourALS22,BFP23,YYGreedy26} analyzes the Greedy algorithm when the requests are i.i.d. uniform on $[0, 1]^d$.

\section{Proof of \Cref{thm:finite-sample-match-ineqn}}

We first establish \eqref{eq:target} by using \eqref{eq:pool-growth}.
Note that \eqref{eq:target} holds vacuously for $n = 1$, and assume for induction that \eqref{eq:target} holds for $n - 1$ with $n \geq 2$.
It follows that
\begin{equation*}
 \begin{aligned}
 S(n) &\leq \left(2-\frac1{\sqrt{n-1}}\right)\OPT(n-1)+\frac{\OPT(n)}n \\
 &\le\left(2-\frac1{\sqrt{n-1}}\right)\left(1-\frac1{2n}\right)\OPT(n)+\frac{\OPT(n)}n\\
 &=\left(2-\frac{1-1/(2n)}{\sqrt{n-1}}\right)\OPT(n)\\
 &\le\left(2-\frac1{\sqrt n}\right)\OPT(n),
 \end{aligned}
\end{equation*}
where the first inequality holds by the inductive hypothesis, the second inequality follows from \eqref{eq:pool-growth}, and the last inequality holds since $1-1/(2n)=(1+(n-1)/n) / 2\ge\sqrt{(n-1)/n}$ by the AM-GM inequality.

It remains to show \eqref{eq:pool-growth}, which holds vacuously for $n = 1$.
Assume that $n \geq 2$, and \eqref{eq:pool-growth} can be equivalently written as
\begin{equation}\label{eq:per-edge-target}
 \frac{\OPT(n-1)}{n-1}
 \le\left(1+\frac1{2n-2}\right)\frac{\OPT(n)}n.
\end{equation}
In other words, we aim to show that the average matching cost does not decrease too much after increasing the matching size by one.

After sampling $n$ points, we view them as distinct labels even if they may share common locations, and we will duplicate them to create larger instances.
For $t\ge n$, denote $U_{n,t}$ as the uniform distribution on the compositions of $t$ into $n$ parts, i.e., $\{\bfm \in \Z_{> 0}^n \mid \norm{\bfm}_1 = t\}$.
For a composition $\bfm=(m_1,\ldots,m_n)$, we sample $n$ servers and $t$ requests independently from $\D$, and create $m_i - 1$ copies of each server $i$ so that there are $\norm{\bfm}_1 = t$ servers in total.
Let $F(\mathbf{m})$ denote the expected average matching cost between these $t$ servers and $t$ i.i.d.\ requests drawn independently from
$\D$.
Since the $n$ server locations are i.i.d., $F$ is symmetric in
its arguments, i.e., $F(m_1,\ldots,m_n)
= F(m_{\pi(1)},\ldots,m_{\pi(n)})$ for every permutation
$\pi$ of $[n]$, and satisfies $F(1,\ldots,1)=\OPT(n)/n$.

As our first observation, for a composition $\bfm$ with $\norm{\bfm}_1 = t$, choosing one of the $t$ servers uniformly at random and duplicating its corresponding label preserves the expected value of $F$.
In other words, each label $i$ is chosen to be duplicated with probability $m_i / t$.
We call this operation \emph{duplication}.
In other words, let $\Dup(\bfm)$ denote the random composition resulting from duplicating $\bfm$, then $\E[F(\Dup(\bfm))] = F(\bfm)$.
Moreover, by the standard analysis of P\'olya's urn (see, e.g., \cite[Lemma 2.7]{LevinPeres17}), if $\bfM$ is drawn from $U_{n, t}$, then $\Dup(\bfM)$ follows $U_{n, t + 1}$.
We formalize these properties of duplication in the following lemma, whose proof is deferred to Section~\ref{sec:duplication-proof}.

\begin{lemma}\label{lem:duplication}
The following properties hold for duplication.
\begin{enumerate}[label=(D\arabic*)]
    \item\label{D:2}  For every composition $\bfm$, we have $\E[F(\Dup(\bfm))]=F(\bfm)$.
    \item\label{D:1} If $\bfM\sim U_{n,t}$, then $\Dup(\bfM)\sim U_{n,t+1}$.
\end{enumerate}
\end{lemma}

\begin{remark}
\cite[Lemma 8]{BansalEtAl26} shows that duplication does not increase the expected average matching cost, and \Cref{lem:duplication}\ref{D:2} strengthens this result by showing that the expected average matching cost is indeed preserved precisely.
\end{remark}

By \Cref{lem:duplication}, for any $t \geq n$, applying duplication $t - n$ times to $\bfm = (1, 1, \ldots, 1)$ gives
\begin{equation}\label{eq:integral-representation}
 \E_{\bfM\sim U_{n,t}} F(\bfM)=\frac{\OPT(n)}n.
\end{equation}
To prove \eqref{eq:per-edge-target}, we seek an operation on $\bfM \sim U_{n,t}$ such that the resulting (random) composition $\bfM'$ follows $U_{n-1, t'}$ and satisfies $\E[F(\bfM')] \leq (1 + 1 / (2n-2)) \E[F(\bfM)]$, since it follows by \eqref{eq:integral-representation} that $\E F(\bfM') = \OPT(n-1)/(n-1)$.
Note that $t$ and $t'$ can be different.

We now introduce the desired operation, which we call \emph{absorption}, and we denote $\Abs(\bfm)$ as the (random) composition resulting from absorbing $\bfm$.
This operation only works for compositions that have at least two singletons, i.e., $m_i = m_j = 1$ for different $i$ and $j$.
To obtain $\Abs(\bfm)$ for such a composition $\bfm$:
\begin{enumerate}
    \item Sample $\bfM$ from $\Dup(\bfm)$, and let $i$ be the label that gains a copy.
    \item Sample $j$ uniformly at random among all singletons of $\bfM$.
    \item Relabel the unique server with label $j$ as label $i$ and delete label $j$. That is, we replace its sampled location $X_j$ with $X_i$, so that all $m_i+2$ servers with label $i$ share the same location $X_i$. We say that label $i$
``absorbs'' label $j$.
\end{enumerate}
Equivalently, absorption chooses one of the $t$ servers uniformly at random, adds two copies to the label of the chosen server, and deletes a uniformly random singleton.
For a composition $\bfm \in \Z_{>0}^n$ with $\norm{\bfm}_1 = t$, $\Abs(\bfm)$ produces a (random) composition $\bfM$ with $n - 1$ labels and $\norm{\bfM}_1 = t + 1$.

In order for absorption to satisfy the desired requirements, we claim that $t$ must be $2n-2$.
Let $\bfM \sim U_{n,t}$.
Since absorption only works for compositions with at least two singletons, every composition in the support of $U_{n,t}$ must have at least two singletons, which requires $t \leq 2n-2$.
Moreover, to ensure $\Abs(\bfM)$ follows $U_{n-1,t'}$, assume for contradiction that $t < 2n-2$, then there exists a composition $\bfm$ with $n - 1$ labels and $\norm{\bfm}_1 = t + 1$ such that $\norm{\bfm}_{\infty} \leq 2$.
Nevertheless, $\Abs(\bfM)$ has one entry no smaller than three, and hence some compositions in the support of $U_{n-1,t+1}$ cannot be reached.
Consequently, $t = 2n-2$ remains the only feasible choice.
We formalize the properties of absorption in the following lemma, whose proof is deferred to Section~\ref{sec:two-routes}.

\begin{lemma}\label{lem:absorption}
The following properties hold for absorption.
\begin{enumerate}[label=(A\arabic*)]
\item\label{A:2} For every composition $\bfm$ with $\norm{\bfm}_1 = t$ and at least two singletons,
\begin{equation}\label{eq:deletion-square}
 \E[F(\Abs(\bfm))]\le\left(1+\frac1t\right)F(\bfm).
\end{equation}
\item\label{A:1} If $\bfM\sim U_{n,2n-2}$, then $\Abs(\bfM)\sim U_{n-1,2n-1}$.
\end{enumerate}
\end{lemma}

Next, we complete the proof of \eqref{eq:per-edge-target}.
Take $\bfM\sim U_{n,2n-2}$ and set $\bfM'=\Abs(\bfM)$.
By \Cref{lem:absorption}, $\bfM'\sim U_{n-1,2n-1}$, the same distribution as if we had started with $n-1$ labels and applied duplication $n$ times.
Consequently,
\begin{equation*}
 \begin{aligned}
 \frac{\OPT(n-1)}{n-1}
 =\E F(\bfM')
 \le\left(1+\frac1{2n-2}\right)\E F(\bfM)
 =\left(1+\frac1{2n-2}\right)\frac{\OPT(n)}n,
 \end{aligned}
\end{equation*}
where both equalities hold by \eqref{eq:integral-representation}, and the inequality holds by \eqref{eq:deletion-square}.

\subsection{Proof of \Cref{lem:duplication}}
\label{sec:duplication-proof}

\ref{D:2} follows from the matching-cost identity provided in the following claim.
Specifically, fix $t+1$ requests and $t$ servers, and there are two approaches to supply the missing server.
On one hand, we can duplicate one of the existing servers, and there are $t$ server options.
On the other hand, we can place the additional server at the location of a request (note that there always exists an optimal matching that matches the added server to the chosen request), and there are $t + 1$ request options.
We show that the total matching costs from the two approaches, aggregating over all options, are the same.

For a multiset $A$, denote $kA$ as the multiset obtained by making $k$ copies of each element of $A$, and hence $kA$ contains $k|A|$ elements.
For multisets $A, B \subseteq \calX$ with $|A| = |B|$, denote $\OPT(A, B)$ as the minimum cost of all perfect matchings between $A$ and $B$.

\begin{claim}\label{cla:matching-cost-identity}
Let $A$ consist of $t+1$ requests and $B$ consist of $t$ servers.
Then,
\begin{equation}\label{eq:tree-marginal}
 \sum_{u\in A}\OPT(A\setminus\{u\},B)
 =\OPT(tA,(t+1)B)
 =\sum_{v\in B}\OPT(A,B\uplus\{v\}).
\end{equation}
\end{claim}

\begin{proof}
We first show that both sums in \eqref{eq:tree-marginal} are at least $\OPT(tA, (t + 1)B)$.
\begin{itemize}
\item For the first sum, take an optimal matching between $A\setminus\{u\}$ and $B$ for each $u\in A$.
Notice that each request appears in exactly $t$ of these $t+1$ matchings, and each server appears in all $t+1$ matchings.
Combining all these matchings gives a perfect matching between $tA$ and $(t+1)B$ with cost $\sum_{u \in A} \OPT(A \setminus \{u\}, B)$.
\item For the second sum, take an optimal matching between $A$ and $B\uplus\{v\}$ for each $v\in B$.
Notice that each request appears once in each of these $t$ matchings, and each server appears $t+1$ times in total, once in each matching and twice when it is duplicated.
Combining all these matchings gives a perfect matching between $tA$ and $(t+1)B$ with cost $\sum_{v \in B} \OPT(A, B \uplus \{v\})$.
\end{itemize}
Hence, both sums are at least $\OPT(tA,(t+1)B)$.

Conversely, take an optimal matching between $tA$ and $(t+1)B$, and identify the $t$ copies of each request and the $t+1$ copies of each server.
In the resulting bipartite multigraph $G$, each request has degree $t$ and each server has degree $t+1$.
By a classical result of K\H{o}nig~\cite[Theorem~\sourceref{AkiyamaKano11}{2.2}]{AkiyamaKano11}, the edges of every $k$-regular bipartite multigraph can be partitioned into $k$ perfect matchings.
We will apply this result to two modifications of $G$.
\begin{itemize}
\item
To show that the first sum is at most $\OPT(tA, (t+1)B)$, it suffices to decompose $E(G)$ into $t + 1$ matchings such that (1) exactly one request is unmatched in every matching, and (2) every request is unmatched in exactly one matching.
We obtain a $(t+1)$-regular graph by adding a dummy server and an edge between the dummy server and every request.
Then, we decompose the resulting $(t+1)$-regular graph into $t + 1$ perfect matchings.
Removing the dummy server gives the desired matchings.
\item
To show that the second sum is at most $\OPT(tA, (t+1)B)$, it suffices to decompose $E(G)$ into $t$ parts such that (1) each part covers all servers and all requests with exactly one server being covered twice, and (2) each server is covered twice in exactly one part.
We obtain a $t$-regular graph by creating a dummy server and redirecting one arbitrary edge incident to each server to the dummy server.
Then, we decompose the resulting $t$-regular graph into perfect matchings, and notice that each matching contains exactly one redirected edge.
Restoring these edges to the original servers and deleting the dummy server gives the desired decomposition.
\end{itemize}
This concludes the proof.
\end{proof}
To prove \ref{D:2}, fix a composition $\bfm \in \Z_{>0}^n$ with $\norm{\bfm}_1 = t$.
Sample $n$ server locations $X_1,\ldots,X_n$ and $t+1$ request locations $Y_1,\ldots,Y_{t+1}$ independently from $\D$.
Let $A$ consist of these $t+1$ requests, and let $B$ contain $m_i$ copies of server $i$ at $X_i$ for each $i \in [n]$.
We apply \Cref{cla:matching-cost-identity} to $A$ and $B$ and take expectations over the sampled locations.
\begin{itemize}
\item By symmetry, deleting each request $j$ leaves $t$ i.i.d.\ requests from $\D$, independent of $B$.
Hence, each of the $t+1$ terms in the first sum of \eqref{eq:tree-marginal} has expectation $tF(\bfm)$.
\item Duplicating a server with label $i$ gives composition $\bfm+e_i$, where $e_i$ is the $i$th unit vector.
Consequently, in the second sum of \eqref{eq:tree-marginal}, each of the $m_i$ terms for label $i$ has expectation $(t+1)F(\bfm+e_i)$.
\end{itemize}
As a result, \eqref{eq:tree-marginal} implies that
\begin{equation}\label{eq:weighted-duplication}
 \sum_{i=1}^n m_i F(\bfm+e_i)=tF(\bfm).
\end{equation}
Since a uniformly chosen server copy from $B$ has label $i$ with probability $m_i/t$, it follows that
\[
 \E[F(\Dup(\bfm))]
 =\sum_{i=1}^n\frac{m_i}{t}F(\bfm+e_i)
 =F(\bfm),
\]
as desired.

\ref{D:1} follows from the standard analysis of P\'olya's urn~\cite[Lemma~\sourceref{LevinPeres17}{2.7}]{LevinPeres17}.

\subsection{Proof of Lemma~\ref{lem:absorption}}
\label{sec:two-routes}

\paragraph{Proof of \ref{A:1}.}
Let $\bfM\sim U_{n,2n-2}$.
Recall that we can sample $\Abs(\bfM)$ by choosing a server copy uniformly at random, adding two copies at its label, and deleting a uniformly random singleton.
Let $J$ denote the index of the deleted singleton.
Fix a composition $\bfm \in \Z_{>0}^{n-1}$ with $\norm{\bfm}_1 = 2n-1$ and an index $j\in[n]$.
We will show that
\begin{align}\label{eqn:p-abs-M-mp-J-j}
 \Prob(\Abs(\bfM)=\bfm,J=j)
 = \frac{1}{(2n-2) \binom{2n-3}{n-1}},
\end{align}
and summing over $j \in [n]$ gives
\[
 \Prob(\Abs(\bfM)=\bfm)
 =\frac{n}{(2n-2)\binom{2n-3}{n-1}}
 =\frac{1}{\binom{2n-2}{n-2}},
\]
implying $\Abs(\bfM)\sim U_{n-1,2n-1}$.
Let $\bfm' := (m_1, \ldots, m_{j-1}, 1, m_j, \ldots, m_{n-1})$ be the composition obtained by inserting a one at position $j$ in $\bfm$.
To compute the probability in \eqref{eqn:p-abs-M-mp-J-j}, notice that the event $(\Abs(\bfM) = \bfm)\land (J = j)$ occurs if and only if the composition obtained after adding two copies is $\bfm'$, and its $j$th entry is the chosen deleted singleton.
\begin{itemize}
\item \textbf{Adding two copies.}
Let $I$ be the label of the chosen server copy and $s:=|\{i:m_i'=1\}|$ denote the number of singletons in $\bfm'$.
To obtain $\bfm'$ with $I=i$, we must have $m_i'\ge3$ and $\bfM=\bfm'-2e_i$.
Given this input composition $\bfM$, the probability of choosing a server copy with label $i$ is $(m_i'-2)/(2n-2)$.
Since $\bfM\sim U_{n,2n-2}$, we have
\begin{equation}\label{eq:absorption-count}
\begin{aligned}
 \Prob(\bfM+2e_I=\bfm')
 &=\sum_{i:\,m_i'\ge3}\Prob(\bfM=\bfm'-2e_i,I=i)\\
 &=\frac{1}{\binom{2n-3}{n-1}}\sum_{i:\,m_i'\ge3}\frac{m_i'-2}{2n-2}
 =\frac{s}{(2n-2)\binom{2n-3}{n-1}},
\end{aligned}
\end{equation}
where the last equality holds since $\sum_{i=1}^n(m_i'-2)=0$ and hence $\sum_{i: m_i' \geq 3} (m_i' - 2) = s$.
\item \textbf{Deleting a singleton.}
Conditional on obtaining $\bfm'$ after adding two copies, each of its $s$ singletons is equally likely to be deleted.
Since $m_j'=1$, we have
\begin{align}\label{eqn:pro-J-j-mid-bfM}
 \Prob(J=j\mid\bfM+2e_I=\bfm')=\frac1s.
\end{align}
\end{itemize}
Combining \eqref{eq:absorption-count} and \eqref{eqn:pro-J-j-mid-bfM} gives
\[
 \Prob(\Abs(\bfM)=\bfm,J=j)
 =\frac{s}{(2n-2)\binom{2n-3}{n-1}}\cdot\frac{1}{s}
 = \frac{1}{(2n-2)\binom{2n-3}{n-1}},
\]
proving \eqref{eqn:p-abs-M-mp-J-j}.

\paragraph{Proof of \ref{A:2}.}
For the rest of the proof, fix a composition $\bfm \in \Z_{>0}^n$ with $\norm{\bfm}_1 = t$ and at least two singletons.
Assume without loss of generality that $m_{n-1}=m_n=1$.

Recall that, to prove \Cref{lem:duplication}\ref{D:2}, we started with $t+1$ requests and $t$ servers.
Placing an extra server at each request location in turn and summing the matching costs recovers $F(\bfm)$, while placing an extra server at each server location in turn and summing the matching costs recovers $\E[F(\Dup(\bfm))]$.
We then show in \Cref{cla:matching-cost-identity} that the overall matching costs from these two approaches of adding the extra server are identical.

We adopt a similar strategy to analyze absorption.
Recall that here we duplicate a server label twice and delete a singleton.
Equivalently, we uniformly sample an \emph{absorbing server}, duplicate this server, and let it absorb a uniformly random singleton.
Since all remaining singleton labels are exchangeable after conditioning on the choice of the absorbing server, we set aside an arbitrary singleton server, leaving two missing servers.
We consider two approaches of adding the extra two servers: (1) placing both servers at a request location in turn, and (2) placing both servers at a server location in turn.
As we will see, the overall matching cost from the first approach recovers $F(\bfm)$, while that from the second approach recovers $\E[F(\Abs(\bfm))]$.
Nevertheless, these two total matching costs can generally differ, and we compare them by utilizing the Lipschitz property of the matching cost as a function of the location of the two extra servers.

Sample the $t+1$ requests in $A$ and the $n$ servers independently from $\D$.
Recall that the last two labels of $\bfm$ are singletons, and let $X,Y$ be the locations of labels $n-1,n$, respectively.
Let $C$ be the multiset of the $t-2$ server copies corresponding to the first $n-2$ labels.
Set aside the server at $Y$ and let
\[
 G(z):=\OPT(A,C\uplus\{X,z,z\})
\]
be the optimal matching cost when we place both extra servers at location $z$.
By the symmetry among singletons, $X$ and $Y$ are interchangeable, and hence
\begin{align}
 \E G(X)&=\E\OPT(A,C\uplus\{Y,Y,Y\}),\label{eq:singleton-absorption}\\
 \E G(Y)&=\E\OPT(A,C\uplus\{X,X,Y\}).\label{eq:singleton-duplication}
\end{align}

We now analyze the overall matching costs of two different approaches to add the two servers.
\begin{itemize}
\item \textbf{Placing both servers at request locations.}
Suppose that we place both servers at the location of request $u\in A$.
There must exist an optimal matching that matches $u$ with one of the two added servers at zero cost, and the remaining servers are $C\uplus\{X,u\}$.
Since the location of $u$ is independent of the remaining requests and the other server locations, it supplies a fresh sample from $\D$ to replace $Y$, and hence $\E G(u)=tF(\bfm)$.
Summing over the $t+1$ requests in $A$ gives
\begin{align}\label{eqn:sum-request-lemma2ii}
 \E\sum_{u\in A}G(u)=t(t+1)F(\bfm).
\end{align}

\item \textbf{Placing both servers at server locations.}
After setting aside $Y$, the remaining servers are $C\uplus\{X\}$.
For each server $v\in C\uplus\{X\}$, placing both extra servers at $v$ gives matching cost $G(v)$, and this corresponds to the label of $v$ absorbing the singleton at $Y$.
It remains to account for the possibility that $Y$ becomes the absorbing server.
By \eqref{eq:singleton-absorption}, this choice has the same expected matching cost as choosing $X$ to absorb singleton $Y$.
Summing over the $t$ equally likely choices for the absorbing server, with the choice of $Y$ being replaced by the choice of $X$, and noting that each matching contains $t+1$ pairs gives
\begin{align}\label{eqn:sum-server-lemma2ii}
 \E\left[\sum_{v\in C}G(v)+2G(X)\right]=t(t+1)\E[F(\Abs(\bfm))].
\end{align}
\end{itemize}

Now, we compare the total costs of placing the extra servers, for which we need the $2$-Lipschitz property of $G$.
To see this property, take an optimal matching for $G(u)$ and move both added servers from $u$ to $v$ without changing their matches.
By the triangle inequality, each of the two affected edges increases in length by at most $d(u,v)$, implying $G(v) \leq G(u) + 2d(u, v)$.
Similarly, we can show that $G(u) \leq G(v) + 2d(u, v)$, concluding the $2$-Lipschitz property of $G$.

Note that the sum in \eqref{eqn:sum-request-lemma2ii} has $t+1$ terms, whereas the sum in \eqref{eqn:sum-server-lemma2ii} has $t$ terms.
We add $G(Y)$ to the latter sum in order to pair the terms in both sums, and hence it becomes $\sum_{v \in B} G(v)$ where $B := C\uplus\{X,X,Y\}$.
Let $\calM$ be an optimal matching between $A$ and $B$.
The Lipschitz property of $G$ gives
\begin{equation}\label{eq:matched-completions}
 \sum_{v\in B}G(v)-\sum_{u\in A}G(u)
 =\sum_{(u,v)\in\calM}\bigl(G(v)-G(u)\bigr)
 \le 2\sum_{(u,v) \in \calM} d(u,v)
 =2\OPT(A,B).
\end{equation}
It follows from \eqref{eq:singleton-duplication} that $\E\OPT(A,B)=\E G(Y)$.
Taking expectations in \eqref{eq:matched-completions} and using \eqref{eqn:sum-request-lemma2ii} and \eqref{eqn:sum-server-lemma2ii} then yields
\begin{equation*}
 t(t+1)\E[F(\Abs(\bfm))]+\E G(Y)
 \le t(t+1)F(\bfm)+2\E G(Y).
\end{equation*}
Canceling $\E G(Y)$ from both sides and dividing by $t+1$ gives
\begin{equation*}
 t\bigl(\E[F(\Abs(\bfm))]-F(\bfm)\bigr)\le\frac{\E G(Y)}{t+1},
\end{equation*}
and it suffices to show that $\E G(Y) / (t + 1) \leq F(\bfm)$.

Let $q$ be the label of server $Y$.
Since $G(Y)$ is the optimal total cost after duplicating label $q$, we have $\E G(Y) / (t + 1) = F(\bfm+e_q)$.
We will show that, among all choices of a label to duplicate, duplicating a singleton minimizes the expected average matching cost.
Specifically, we show that
\begin{align}\label{eqn:Fbfm-eq-leq-F-bfm-ei}
 F(\bfm+e_q)\le F(\bfm+e_i)\qquad\text{for every }i\in[n].
\end{align}
Averaging these inequalities with weights $m_i/t$ and applying \eqref{eq:weighted-duplication} gives
\begin{equation*}
 F(\bfm+e_q)=\min_{i\in[n]}F(\bfm+e_i)
 \le \frac1t\sum_{i=1}^n m_i F(\bfm+e_i)=F(\bfm),
\end{equation*}
as desired.

To prove \eqref{eqn:Fbfm-eq-leq-F-bfm-ei}, we establish the following more general property of $F$.
For $\bfx,\bfy\in\R^n$, we say that $\bfx$ \emph{majorizes} $\bfy$ if $\bfy$ lies in the convex hull of the permutations of $\bfx$ (we refer to \cite{MarshallOlkinArnold11} for an introduction to majorization theory).

\begin{claim}\label{cla:schur-convexity}
Let $\bfx,\mathbf y\in\Z_{>0}^n$ be compositions with $\norm{\bfx}_1 = \norm{\bfy}_1$.
If $\bfx$ majorizes $\mathbf y$, then $F(\bfx)\ge F(\mathbf y)$.
\end{claim}

\begin{proof}
Let $r=\norm{\bfx}_1=\norm{\bfy}_1$.
Since $\bfx$ majorizes $\bfy$, express $\bfy=\sum_{\ell=1}^k\lambda_\ell\bfx^{(\ell)}$ as a convex combination of permutations $\bfx^{(1)},\ldots,\bfx^{(k)}$ of $\bfx$.
Draw $n$ server locations $X_1,\ldots,X_n$ and $r$ request locations $Y_1,\ldots,Y_r$ independently from $\D$.
Let $A$ be the multiset of these $r$ requests.
For any composition $\bfm \in \Z_{>0}^n$ with $\norm{\bfm}_1 = r$, let $B(\bfm)$ be the multiset containing $m_i$ copies of server $i$ at $X_i$ for each $i\in[n]$.
Define
\[
 T(\bfm):=\OPT(A,B(\bfm)).
\]
By definition, $\E T(\bfm)=rF(\bfm)$.

Fix the sampled server and request locations.
For each $\ell\in[k]$, let $\calM_\ell$ be an optimal matching between $A$ and $B(\bfx^{(\ell)})$.
We construct a feasible transportation plan for $\bfy$ by sending $\lambda_\ell$ units of flow along each edge of $\calM_\ell$ for every $\ell\in[k]$.
In the resulting transportation plan, each request receives $\sum_{\ell=1}^k\lambda_\ell=1$ unit, and each server label $i$ supplies $\sum_{\ell=1}^k\lambda_\ell x_i^{(\ell)}=y_i$ units.
Thus, the plan is feasible for $\bfy$ and has total cost $\sum_{\ell=1}^k\lambda_\ell T(\bfx^{(\ell)})$.

Since all supplies and demands are integral, the transportation problem admits an integral optimum, which assigns exactly $y_i$ requests to label $i$.
Matching these requests to the $y_i$ copies of each label $i$ gives
\[
 T(\bfy)\le\sum_{\ell=1}^k\lambda_\ell T(\bfx^{(\ell)}).
\]
Taking expectations over the sampled locations and dividing by $r$ yields
\[
 F(\bfy)\le\sum_{\ell=1}^k\lambda_\ell F(\bfx^{(\ell)})=F(\bfx),
\]
where the equality follows from the symmetry of $F$.
\end{proof}

We now prove \eqref{eqn:Fbfm-eq-leq-F-bfm-ei}.
For any $i\ne q$, the composition $\bfm+e_q$ is obtained from $\bfm+e_i$ by replacing the two coordinates $(m_i+1,1)$ with $(m_i,2)$.
Since $m_i\ge1$, the latter pair lies on the line segment joining $(m_i+1,1)$ and $(1,m_i+1)$.
Hence, $\bfm+e_i$ majorizes $\bfm+e_q$, and \eqref{eqn:Fbfm-eq-leq-F-bfm-ei} follows immediately from \Cref{cla:schur-convexity}.

\section{Proof of \Cref{cor:euclidean}}

In dimensions one and two, we show in the following lemma that the last $n - \lceil n / 4 \rceil$ terms in $S(n)$ contribute roughly $\OPT(n)$, while $\OPT(\lceil n / 4 \rceil)$ is roughly half of $\OPT(n)$.

\begin{lemma}\label{lem:quadrupling}
Let $m:=\ceil{n/4}$.
For the uniform distribution on $[0,1]^d$ with Euclidean distance and $d\in\{1,2\}$,
\begin{equation}\label{eq:gap-increment}
 \lim_{n\to\infty}\frac{\OPT(m)}{\OPT(n)}=\frac12
 \qquad\text{and}\qquad
 \lim_{n\to\infty}\frac{S(n)-S(m)}{\OPT(n)}=1.
\end{equation}
\end{lemma}

The proof of \Cref{lem:quadrupling} is deferred to the end of this section, and we are ready to prove \Cref{cor:euclidean}.
Suppose first that $d\in\{1,2\}$.
Let $m:=\ceil{n/4}$ and write $r_n:= S(n)/\OPT(n)$.
Splitting the sum in $S(n)$ at $m$ and applying \Cref{lem:quadrupling} gives
\begin{equation}\label{eq:cut-thinning}
 r_n=r_m\frac{\OPT(m)}{\OPT(n)}+\frac{S(n)-S(m)}{\OPT(n)}
 =\frac12 r_m+1+o(1),
\end{equation}
where the last equality uses $r_m\le2$ by \eqref{eq:target}.
Since $0\le r_n\le2$, the limit inferior $R:=\liminf_{n\to\infty}r_n$ is finite, and $\liminf_{n\to\infty}r_m=R$.
Taking the limit inferior in \eqref{eq:cut-thinning} gives
\[
 R=\frac12 R+1.
\]
It follows that $R=2$, and the upper bound $r_n\le2$ implies $r_n\to2$.

For $d\ge3$, we have $\OPT(n)=(\beta_d+o(1))n^{1-1/d}$ for some $\beta_d>0$ by~\cite[Eq.~(\sourceref{BoutetMartin02}{15})]{BoutetMartin02}.
Summing $\OPT(j)/j=(\beta_d+o(1))j^{-1/d}$ gives $S(n)=(\frac{d}{d-1}\beta_d+o(1))n^{1-1/d}$, as claimed.

\begin{proof}[Proof of \Cref{lem:quadrupling}]
Define $a_n:=\OPT(n)/\sqrt{n+1}$.
By \eqref{eq:pool-growth},
\begin{equation}\label{eq:sqrt-growth}
 \OPT(n-1)\le\left(1-\frac1{2n}\right)\OPT(n)
 \le\sqrt{\frac{n}{n+1}}\,\OPT(n).
\end{equation}
Dividing \eqref{eq:sqrt-growth} by $\sqrt n$ shows that $a_n$ is nondecreasing.
We first show that $a_m/a_n\to1$ and then deduce both limits in \eqref{eq:gap-increment} from this comparison.

Divide the interval into four equal intervals or the square into four equal squares.
Independently sample $n$ servers and $n$ requests.
In each region $\ell$, let $X_\ell$ and $Y_\ell$ count the servers and requests, respectively, and define $r_\ell:=\min\{X_\ell,Y_\ell,m\}$.
Select the $r_\ell$ servers and $r_\ell$ requests with the smallest indices in this region and match them optimally.
Conditional on the region memberships, the selected points are independent and uniform within their regions.
Since each region has side length at most $1/2$, its conditional expected matching cost is at most $\OPT(r_\ell)/2\le\OPT(m)/2$.

Notice that both $X_\ell$ and $Y_\ell$ have mean $n/4$ and standard deviation $O(\sqrt n)$. As $m=\ceil{n/4}$, we have
$\E[m-r_\ell]\le\E|X_\ell-m|+\E|Y_\ell-m|=O(\sqrt n)$.
Since $4m\ge n$, the total number of unmatched servers over all regions is
\[
 n-\sum_{\ell=1}^4 r_\ell\le\sum_{\ell=1}^4(m-r_\ell),
\]
which is $O(\sqrt n)$ in expectation.
Matching them arbitrarily to the remaining requests at cost at most $\sqrt d$ per pair gives
\begin{equation}\label{eq:square-split}
 \OPT(n)\le 2\OPT(m)+O(\sqrt n).
\end{equation}
If $a_n$ is bounded, then by monotonicity both $a_m$ and $a_n$ converge to the same positive limit.
Otherwise, $a_m\to\infty$, and dividing \eqref{eq:square-split} by $\sqrt{n+1}\,a_m$ gives
\[
 1\le\frac{a_n}{a_m}
 \le 2\sqrt{\frac{m+1}{n+1}}+O\left(\frac1{a_m}\right)
 \longrightarrow 1,
\]
since $m/n\to1/4$.
We conclude in both cases that $a_m/a_n\to1$.

Now, we establish the two limits in \eqref{eq:gap-increment}.
For the first limit, we have
\[
 \frac{\OPT(m)}{\OPT(n)}
 =\frac{a_m}{a_n}\sqrt{\frac{m+1}{n+1}}
 \longrightarrow\frac12.
\]
For the second limit, write $\OPT(j)=a_j\sqrt{j+1}$ and use $a_m\le a_j\le a_n$ for $m<j\le n$ to obtain
\begin{align}\label{eqn:am-euc-an}
 a_m\sum_{j=m+1}^n\frac{\sqrt{j+1}}j
 \le S(n)-S(m)
 =\sum_{j=m+1}^n a_j\frac{\sqrt{j+1}}j
 \le a_n\sum_{j=m+1}^n\frac{\sqrt{j+1}}j.
\end{align}
The sum of $1/\sqrt j$ over $m<j\le n$ differs from $\int_m^n x^{-1/2}\,\mathrm{d}x$ by at most $1/\sqrt m$, and hence
\[
 \begin{aligned}
 \sum_{j=m+1}^n\frac{\sqrt{j+1}}j
 =\sum_{j=m+1}^n\left(\frac1{\sqrt j}+O(j^{-3/2})\right)
 =2(\sqrt n-\sqrt m)+O(n^{-1/2})
 =(1+o(1))\sqrt n,
 \end{aligned}
\]
where we used $\sum_{j=m+1}^n j^{-3/2}\le(n-m)m^{-3/2}=O(n^{-1/2})$ and $m/n\to1/4$.
Since $a_m/a_n\to1$, both bounds in \eqref{eqn:am-euc-an} divided by $\OPT(n)=a_n\sqrt{n+1}$ tend to one, concluding the second limit.
\end{proof}

\section{Stochastic online metric matching with fixed servers}

In this section, we fix the multiset $\calS$ of $n$ servers, and let $\calR_t$ be the multiset of the first $t$ requests with $\calR:=\calR_n$.

\proofheading{\subsection}{Theorem}{thm:known-iid}

As noted after \eqref{eqn:fin-sam-mat-ineqn}, when all servers and requests are independently drawn from $\D$, the expected cost of SOAR is $S(n)$.
By \eqref{eq:target}, SOAR is therefore $2$-competitive in this setting.

We apply the virtual-server reduction of~\cite{YY} to SOAR to obtain an algorithm for fixed servers and stochastic requests.
Before the first arrival, we sample $n$ i.i.d.\ \emph{virtual servers} from $\D$, independently of the requests, and compute a minimum-cost perfect matching between the virtual and fixed servers.
We then run SOAR on the virtual servers and assign each arriving request to the fixed server matched to the virtual server chosen by SOAR.
Since the reduction transforms an $\alpha$-competitive algorithm into a $(2\alpha+1)$-competitive algorithm~\cite[Theorem~\sourceref{YY}{2}]{YY}, the resulting algorithm $\calA$ is $5$-competitive.

It remains to establish the uniform-deletion property for $\calA$.
Condition on the history before an arrival with $k$ remaining servers.
To match the arrival, SOAR first samples $k-1$ independent requests from $\D$ and uniformly shuffles them together with the real request.
It then computes a minimum-cost perfect matching between these $k$ requests and the remaining virtual servers, breaking ties independently of which request is real.
Finally, it realizes the match associated with the real request.
Since the $k$ requests are i.i.d., each remaining virtual server is matched to the real request with probability $1/k$.
The initial matching induces a bijection between the remaining virtual and fixed servers, and hence $\calA$ also matches the arrival to each remaining fixed server with probability $1/k$.

\proofheading{\subsection}{Theorem}{cor:unknown-iid}

For a nonempty finite multiset $A$, let $\mu_A:= |A|^{-1}\sum_{x\in A}\delta_x$ denote its empirical distribution.
The 1-Wasserstein distance $W_1(\mu,\nu)$ is the infimum of $\E[d(X,Y)]$ over couplings $(X,Y)$ of $\mu$ and $\nu$.
When $|A|=|B|=h$, scaling all masses by $h$ and using integrality of the transportation problem gives $W_1(\mu_A,\mu_{B})=\OPT(A,B)/h$.

For $1\le k\le n$, let $\calS_k$ be a uniform $k$-subset of $\calS$, independent of the requests.
We first show that
\begin{equation}\label{eq:fixed-subset}
 \sum_{k=1}^n\E[W_1(\mu_{\calS_k},\D)]\le 5\E[\OPT(\calS,\calR)].
\end{equation}
Consider the algorithm $\calA$ guaranteed by \Cref{thm:known-iid}.
By its uniform-deletion property, the set of the last $k$ remaining servers is identically distributed as $\calS_k$.
Condition on the history just before the next arrival and denote the set of remaining servers by $A$.
Since the next request has distribution $\D$ and its assigned server has distribution $\mu_A$, their joint distribution is a coupling of $\D$ and $\mu_A$.
As a result, the conditional expected cost of matching the next request is at least $W_1(\mu_A,\D)$.
Taking expectations and summing over arrivals bounds the left-hand side of \eqref{eq:fixed-subset} by the expected cost of $\calA$.
The claim now follows from the competitive guarantee of $\calA$.

By~\cite[Lemma~\sourceref{FMV26}{6.2(b)}]{FMV26},\footnote{Although the lemma is stated for finite metric spaces, its proof extends directly to arbitrary metric spaces, since it relies only on exchangeability of the requests and optimal couplings of finitely supported empirical measures.} the expected cost of Empirical-Fair-Bias for matching arrival $t$ is precisely $\E[W_1(\mu_{\calS_{n-t+1}},\mu_{\calR_t})]$.
Let $\calR'_t$ be a multiset of $t$ i.i.d.\ samples from $\D$, drawn independently of $\calR_t$.
Since $\E[\mu_{\calR'_t}\mid\calR_t]=\D$, the convexity of $W_1$ in its first argument gives
\[
 \E[W_1(\D,\mu_{\calR_t})]
 \le \E[W_1(\mu_{\calR'_t},\mu_{\calR_t})]
 =\frac{\OPT(t)}t.
\]
Summing over $t$ gives
\begin{equation}\label{eq:fixed-iid-cost}
 \sum_{t=1}^n\E[W_1(\D,\mu_{\calR_t})]
 \le S(n)\le 2\OPT(n)\le 4\E[\OPT(\calS,\calR)],
\end{equation}
where the second inequality follows from \eqref{eq:target}, and the third inequality holds by \cite[Lemma~\sourceref{YY}{6}]{YY}.
Consequently,
\begin{equation*}
 \begin{aligned}
 \E[\text{cost of Empirical-Fair-Bias}]
 &=\sum_{t=1}^n\E[W_1(\mu_{\calS_{n-t+1}},\mu_{\calR_t})]\\
 &\le\sum_{k=1}^n\E[W_1(\mu_{\calS_k},\D)]
    +\sum_{t=1}^n\E[W_1(\D,\mu_{\calR_t})]\\
 &\le 9\E[\OPT(\calS,\calR)],
 \end{aligned}
\end{equation*}
where the first inequality holds by the triangle inequality, and the last inequality follows from \eqref{eq:fixed-subset} and \eqref{eq:fixed-iid-cost}.

\section*{Acknowledgements}

The authors thank David Wajc for his valuable comments on the manuscript.
In an interactive process guided by the authors, GPT-5.6 Sol found an earlier proof with factor $3$.
The authors independently verified that argument and subsequently used AI assistance to develop the proof of the sharp factor $2$, establish the finite-sample correction, and refine the exposition.
The authors take full responsibility for the final manuscript.

\bibliographystyle{alpha}
\begingroup
\raggedright
\bibliography{references}
\endgroup

\clearpage
\appendix
\section[\texorpdfstring{Sharpness of Theorem~\ref*{thm:finite-sample-match-ineqn}}{Sharpness of Theorem \getrefnumber{thm:finite-sample-match-ineqn}}]%
  {Sharpness of Theorem~\ref{thm:finite-sample-match-ineqn}}\label{app:sharpness}

Assume that $\D$ is uniformly distributed over two locations with distance one.
When there are $j$ servers and $j$ requests, all independently drawn from $\D$, let $X_j$ be the number of servers at the first location plus the number of requests at the second location.
Then, $X_j\sim\mathrm{Binomial}(2j,1/2)$, and there are exactly $|X_j-j|$ matches in any optimal matching whose involved server and request belong to different locations.
By the formula for the binomial mean absolute deviation~\cite[Equation~\sourceref{BK13}{(1)}]{BK13},
\[
 \OPT(j)=\E|X_j-j|=\frac{j}{4^j}\binom{2j}{j},
\]
and it follows that
\begin{equation}\label{eq:binary-increment}
 \frac{\OPT(j)}{j}=2\bigl(\OPT(j+1)-\OPT(j)\bigr).
\end{equation}
Taking $j=n-1$ in \eqref{eq:binary-increment} and rearranging gives, for every $n\ge2$,
\[
 \frac{\OPT(n)}{n}
 =\left(2-\frac1n\right)\bigl(\OPT(n)-\OPT(n-1)\bigr).
\]
Since $2-1/n\to2$, the constant $2$ in \eqref{eq:pool-growth} is sharp.

Summing \eqref{eq:binary-increment} over $j\in[n]$ and using $\OPT(1)=1/2$ gives $S(n)=2\OPT(n+1)-1$.
Consequently, by \eqref{eq:binary-increment} and Stirling's formula,
\[
 \frac{S(n)}{\OPT(n)}
 =2+\frac1n-\frac1{\OPT(n)}
 =2-\sqrt{\frac{\pi}{n}}+o(n^{-1/2}).
\]

\end{document}